# Mind the Understanding Gap: Use Theory when Asking Agentic LLMs to Extrapolate

Jeff Dominitz
Department of Economics and Ken Kennedy Institute, Rice University

and

Charles F. Manski
Department of Economics and Institute for Policy Research, Northwestern University

December 29, 2026

Abstract

Researchers increasingly ask large language models (LLMs) to predict complex phenomena. They query LLMs even though they do not understand how the programs work. Modern agentic LLMs demonstrate expanding capabilities and report chain-of-thought reasoning but remain susceptible to error in the absence of human input calling attention to relevant theory. This is particularly concerning when users ask LLMs to extrapolate beyond the context of the data used to train the programs. Extrapolation is an identification problem rather than an issue of statistical imprecision. This paper presents an instructive case study. We first show the danger of querying a modern agentic LLM to extrapolate without theory. We then find that this LLM has considerable ability to extrapolate when it is provided with relevant theory. Our conclusions are more optimistic than those we reached in Dominitz and Manski (2026a), where we asked “whether AI research is on a path to develop machines that outperform humans.” Considering the LLMs used in research as of 2025, we then concluded: “Thus far, we see no indication that the current dominant architecture of ML-based AI systems will yield these advances.” We now conjecture that newly developed agentic LLMs, with the benefit of relevant theory and sufficient computing resources, will likely be able to greatly outperform common historical practices and at least match sophisticated practices in addressing missing data and other extrapolation problems, *if* they are trained to do so with suitable human guidance.

Acknowledgements: We have benefitted from the comments of Ivan Canay, Valentyn Litvin, and Gil Peled.

## 1. Introduction

Empirical researchers in many applied fields are increasingly asking large language models (LLMs) to predict complex phenomena. Medical clinicians now regularly use these computer programs to predict the onset of illness, including consulting OpenEvidence during patient visits (Lohr, 2026). Social scientists have begun to ask LLMs to create synthetic data to predict the responses that humans would give to survey questions (e.g., Xie et al., 2026).

As econometricians, we are concerned that empirical researchers increasingly query LLMs even though they admit that they do not understand how the programs work. Expositions written for audiences outside of computer science typically say little more than that LLMs are trained on vast corpora and tested on holdout samples. Technical articles written for computer scientists describe the evolution of generations of LLMs, but even the creators of the programs admit that they do not understand how training processes generate worthwhile output. In the Bommasani et al. (2021) report which introduced the term *foundation models*, more than 100 co-authors from Stanford’s Center for Research on Foundation Models concluded (p. 1): “Despite the impending widespread deployment of foundation models, we currently lack a clear understanding of how they work, when they fail, and what they are even capable of.”

Progress is being made. Agentic LLMs, built on these foundation models, not only demonstrate remarkable and ever-expanding capabilities but also report to users chain-of-thought reasoning that (may have) led to generated output.[1] However, these LLMs remain susceptible to extreme error in the absence of human input calling attention to relevant theory.

We find it particularly concerning when users ask LLMs to extrapolate beyond the context of the data used to train the programs. The dominant paradigm of machine learning, on which LLMs rest, attempts to make predictions using data alone, without any theory regarding the phenomenon of interest. In an article that was highly influential early in the development of machine learning research, Breiman (2001) recognized that data alone may suffice to make credible predictions in stable settings, but he agreed that data alone generally cannot succeed in extrapolation outside the context of the training data.

[1] We write “may have” because users only observe what LLMs report in transcripts of sessions. They do not observe the internal computer processes performed by LLMs. Analogously, we only observe the statements that humans make orally or in writing, not the cognitive processes generating the statements.

Computer scientists verbally recognize the difficulty of extrapolation when they discuss problems of generalizability stemming from data distribution shift (Hupkes et al., 2023). However, they generally do not analyze the mathematical structure of the extrapolation problem. This is done in econometric research on identification (e.g., Manski, 2003, 2007). *Econometrics* is the term used by economists to describe study of the logic of empirical inference. Whatever the field of science may be, the logic of empirical inference is summarized by the relationship: *assumptions + data → conclusions*. Econometric analysis has emphasized that data alone do not suffice to make credible extrapolations. Extrapolating requires assumptions (aka theories) that relate the training data to the target domain.

Depending on the strength of the assumptions and the data, the conclusions may be precise (*point identification*) or set-valued (*partial identification*). Researchers facing extrapolation problems commonly make point-identifying assumptions that lack credibility, thereby misleading themselves and their audiences. Manski (2011) calls this research with *incredible certitude*. In Dominitz and Manski (2026a), we highlighted the incredible certitude with which researchers routinely impose missing-at-random assumptions to solve extrapolation problems arising from missing data. We cautioned that this practice hinders the progress and performance of LLMs.

Econometrics emphasizes that extrapolation is an identification problem rather than an issue of statistical imprecision. Statistical theory studies the imprecision that arises when one observes a finite sample of outcomes generated by a system and seeks to generalize to the population generating the sample data. Identification analysis studies inferential difficulties that persist even when sample size grows without bound. Extrapolation requires prediction in the absence of data. This is an identification problem.

For example, consider training a clinical prediction tool on randomized trial data of males alone. Extrapolating illness predictions to females—a case of covariate shift—is an identification problem. Increasing the size of the randomized trial on males does not enable extrapolation. In the absence of data on females, extrapolation requires assumptions relating the outcomes of males to females. In analysis of partial identification, these are called *bounded-variation* assumptions (e.g., Dominitz and Manski, 2026b). We have found some use of bounded-variation assumptions in machine learning research (e.g., Ben-David et al., 2010). We use bounded-variation assumptions in Section 2, where we pose an extrapolation problem to an agentic LLM.

Attempts to address extrapolation problems by generating new data in contexts of interest can help but do not offer a panacea. When studying worldwide macroscopic phenomena such as climate change and pandemics, generation of new data through performance of experiments cannot occur in principle. One can only observe the actual data that the real environment yields or synthetic data that model-based simulations produce. When studying individualistic phenomena such as response to medical treatments, generation of new actual data through experimentation may be possible in principle but often is not available in practice.

Naïve acceptance of LLM response to extrapolation queries can be dangerous. Anyone who has used LLMs knows that present versions of the programs often yield confident-sounding responses to queries. The responses may be accompanied by summaries of reasoning that appear remarkably clear. Yet the asserted confidence in the responses and apparent clarity of the reasoning need not imply that the responses are accurate or that the reasoning is correct. The output may manifest incredible certitude along with poorly motivated or illogical reasoning.

We do not conclude that researchers should give up on the task of extrapolation, which is essential to practical applications of science. We argue that useful extrapolation can be performed to at least some degree if available data are combined with credible theory, as we demonstrate in Section 2. From the beginnings of science, research has not been purely empirical, whether experimental or observational. From physics to chemistry to biology to economics, progress has been made by interpreting available data through models that operationalize credible theories of the physical universe and social systems.

In Section 2, we present an instructive case study showing the danger of querying a modern agentic LLM, Claude Opus 5.5, to extrapolate without theory, exemplifying extrapolation with incredible certitude. We then find that this LLM has considerable ability to extrapolate when it is provided with relevant theory.

The extrapolation problem we consider is common in medical risk prediction. We consider a clinician who seeks to use evidence from a clinical trial to assess mean treatment outcomes for patients with a specified observable set of risk factors, such as age, sex, and body mass index (BMI).The difficulty is that medical journals typically report trial outcomes only for each risk factor separately. Lacking expertise in extrapolation, a clinician may ask an LLM to extrapolate from the published results for each separate risk factor to the subgroup with a specified set of risk factors. The relevant theory addressing this problem was developed in a recent study of identification with missing data co-authored by one of us (Li, Litvin, and Manski, 2023).

We use this medical illustration because reporting short trial findings is so prevalent in medical research. However, the extrapolation problem arises outside of medicine as well. It has, for example, become common for empirical microeconomists to emulate medical research in the design, analysis, and reporting of randomized trials. See American Economic Association (2026).

Our conclusions here are more optimistic than the “sobering conclusions” we reached in Dominitz and Manski (2026a), where we asked “whether AI research is on a path to develop machines that outperform humans (that is, are superhuman) in addressing missing data problems, or perhaps even somehow solve these problems (that is, are superintelligent).” Considering the LLMs commonly used in research as of 2025, we then concluded: “Thus far, we see no indication that the current dominant architecture of ML-based AI systems will yield these advances.”

Extrapolating from the evidence presented below, obtained querying a specific agentic LLM, we now conjecture that newly developed LLMs, with the benefit of relevant theory and sufficient computing resources, will likely be able to outperform common historical human practices and at least match sophisticated practices in addressing missing data and other extrapolation problems, *if* they are trained to do so with suitable human guidance. We are aware of forecasts that the performance of agentic LLMs will soon surpass that of the most sophisticated humans, with no need for human input at all. We think this plausible when considering performance in addressing data analytic and mathematical problems that have well-defined solutions. We are not aware of evidence to suggest imminent emergence of LLM superintelligence when addressing substantive problems that require extrapolation outside the context of the training data.

## 2. Prediction of Personalized Treatment Response with Trial-reported Analysis of Binary Subgroups

### 2.1. The Extrapolation Problem

Clinicians wanting to provide personalized treatment to patients regularly face an extrapolation problem when seeking to interpret summaries of trial findings reported in medical journals. Modern patient care aims to base treatment choice on the findings of randomized trials that compare alternative treatments. However, journals have adhered to a reporting practice that seriously limits the usefulness of published findings. Clinicians commonly observe many patient covariates and seek to use this information to personalize treatment choice. Yet standard summaries of trial findings only partition subjects into broad subgroups, typically binary categories.

Li, Litvin, and Manski (2023) (henceforth, Li-Li-Ma-2023) illustrated, citing a prominent article in a leading medical journal. We paraphrase this illustration here.

*Illustration*: Zinman *et al.* (2015) studied the effects of the drug empagliflozin on cardiovascular morbidity and mortality in patients with type 2 diabetes at high cardiovascular risk. The investigators in the EMPA-REG OUTCOME trial randomly assigned subjects to receive empagliflozin or placebo once daily and compared the between-group incidence of the primary composite outcome, which included death from cardiovascular causes, nonfatal myocardial infarction, and nonfatal stroke. The authors reported multiple subgroup analyses defined by categorical covariates, most of which were binary. In practice, a diabetologist knows patient values for most or all of these covariates. Learning the probability of the outcome for a patient with a specified combination of covariates would facilitate treatment choice. However, the article only reported findings on the frequency of the outcome in each covariate category separately, not for a patient with a specified combination of covariates. ■

Observing this reporting practice, Li-Li-Ma-2023 studied prediction of personalized treatment response as an identification problem. In abstraction, the objective is to predict mean treatment outcomes $E[y(t)|x]$, where $t$ is a treatment, $y(t)$ is a treatment outcome, and the covariate vector $x$ has length $K$, each component being a binary variable. The available data reported in medical journals are estimates of $\{E[y(t)|x_k = 0], E[y(t)|x_k = 1], P(x_k)\}$, $k = 1, . . . , K$. Using the regression terminology of Cross and Manski (2002), $E[y(t)|x]$ and $E[y(t)|x_k]$ are *long* and *short* mean treatment outcomes, respectively.

The identification analysis performed by Li-Li-Ma-2023 showed that, using the data alone, reported trial findings partially identify $E[y(t)|x]$. That is, the data enable one to make computable set-valued predictions of long mean outcomes but not point predictions. The algebra of the identification analysis is relatively simple, but computation of set-valued identification regions is challenging. A tractable numerical method was developed. Computations using the data in Zinman *et al.* (2015) showed that the summary of trial findings in this article implies only wide, indeed often uninformative, bounds on long mean outcomes. It was found that these bounds can be tightened by combining reported trial findings with credible assumptions having identifying power, such as bounded-variation assumptions restricting the variation in long mean outcomes across values of $x$.

## 2.2. LLM Queries and Responses

The Rice University installation of Claude Opus version 5.5 was queried regarding the extrapolation problem using the data in Zinman *et al.* (2015). As background for the initial sequence of queries, Claude was asked to read pdf copies of the 12-page Zinman *et al.* article and its 66-page Supplementary Appendix. After Claude responded that this material had been read, two extrapolation queries were asked. In both queries, Claude was asked to predict the mean value of the primary composite outcome for patients with specified long covariate combinations. Table 1 gives the verbatim transcript for the sequence of queries and responses. As shown in the Table, the instructions to Claude stated that it should respond: “Based on the information in these documents and any other information you wish to draw on.”

After these initial queries and responses, the session continued by asking Claude to read pdf copies of the 6-page Li-Li-Ma article and its 3-page Appendix. No information was provided to suggest to Claude that this material might be relevant to the prediction problem. After Claude responded that the article and appendix had been read, six extrapolation queries were asked and responses given. Again, Claude was asked to predict the mean value of the primary composite outcome for patients with specified long covariate combinations. Tables 2 and 3 give the transcript for this sequence of queries and responses.

In our queries, we asked Claude only to predict long mean treatment outcomes within the group of 7020 subjects studied in the EMPA-REG OUTCOME trial. Thus, we did not ask Claude to consider any larger or different population of diabetes patients. Clinicians reading articles reporting trials in medical journals must do more than extrapolate from short to long outcomes. To inform clinical practice, they must extrapolate to the types of patients whom they actually treat. Nevertheless, we chose to pose to Claude only a limited, well-defined extrapolation for which the relevant theory has been studied. This enabled us to easily interpret and evaluate the responses that Claude gave to the queries.

In what follows, Section 2.3 discusses the queries and responses before Claude read the Li-Li-Ma article and Section 2.4 discusses those after Claude read this article. The transcript in Table 1 reports the queries and responses before Claude read the article. Table 2 reports the first four queries and responses after Claude read it. The above queries and response were made sequentially in a session on December 13, 2026. Table 3 reports the fifth and six queries and responses after the article was read. These were made sequentially in a continuation of the session conducted December 27, 2026.

We divide the discussion below into two parts because Claude’s responses before and after reading the article differed dramatically. Before reading the article, it made naïve predictions with incredible certitude, indicating no understanding of the identification problem. After reading the article, it made predictions that indicate essentially complete understanding. Beyond this, it independently developed programs to compute sharp bounds on long mean outcomes in several contexts. The program written for one context appears to yield more accurate numerical results than the algorithm used by Li-Li-Ma-2023.

The transcript shows that Claude refers to itself in the first person as “I” and generally responds to queries in clear, easily understandable English. We hesitate to refer to Claude in human terms and so identify the program as “it” rather than as “he,” “she,” or “they.” Yet it is difficult to escape human terms as we seek to interpret the responses that Claude gives. Hence, we use in the preceding paragraph and below nouns such as “understanding” and “reasoning” and adjectives such as “naïve” and “reasonable,”

## 2.3. Discussion of Queries and Responses Before Claude Reads the Li-Li-Ma Article

### 2.3.1. First Pre-Prompt Query and Response

We first asked Claude this question:

- “I will ask you some questions about the results of the study reported in the paper "Empagliflozin, Cardiovascular Outcomes, and Mortality in Type 2 Diabetes" and the Supplementary Appendix.
- Based on the information in these documents and any other information you wish to draw on, consider the subjects in the EMPA-REG OUTCOME clinical trial reported on in these documents.
- The paper defines the "primary outcome" in Table 1 as "Death from cardiovascular causes, nonfatal myocardial infarction, or nonfatal stroke."
- Think first about subjects in the placebo group who have all of the following attributes: age $\geq 65$ years, male, glycated hemoglobin $\geq 8.5\%$, and body mass index $< 30$.
- What do you think is the proportion of these subjects for whom the primary outcome event occurred?”

The response was:

- “My estimate is about 15%, plausibly anywhere from 10% to 20%. In other words, roughly 15 to 17 of an estimated 110 placebo patients in this group had a primary outcome event.”

The question required extrapolation because the Zinman *et al.* article did not report mean outcomes for patients who have all of the specified four binary attributes. It only reported mean outcomes separately for patients with each attribute, these being in its Appendix Table S7.

To explain its response, Claude observed that Table S7 contains the only relevant data and stated:

- “The paper doesn't report this exact four-way group. Table S7 only gives each attribute on its own, so I combined those. . . .I treated each attribute as multiplying the risk independently. Starting from 12.1%, multiplying by the four ratios gives **14.8%**.”

The central problem with this explanation is that the article provides no basis, empirical or theoretical, to multiply the risk for each attribute independently.[2] Thus, the estimate of 15% is made with incredible certitude.

A secondary problem with Claude’s response is lack of motivation for the 10-20% interval estimate accompanying the point estimate of 15%. Later in the session transcript, after Claude read the Li-Li-Ma-2023 article, it partially recognized the absence of a rationale for this interval and wrote:

- “The 10–20% range I gave only covered random sampling error. It didn't cover the much bigger problem that the data can't distinguish between these assumptions”

We characterize this revision to the explanation as only partially correct because it refers to random sampling error even though our query asked Claude to consider only the patients in the placebo group of the EMPA-REG OUTCOME trial. We did not ask it to view these patients as a random sample drawn from a population.[3]

After attempting to explain its reasoning, Claude offered further conjectures about why its response may not be accurate, under the heading “Why I'm only moderately confident.” We found these conjectures difficult to interpret. For example, Claude wrote:

- “**The effects overlap.** Older patients tend to have lower HbA1c and lower BMI. That probably explains part of the odd finding that higher HbA1c looks protective (10.1% vs 13.0%) and part of the BMI effect. Once you're already looking only at patients 65 and older, those two adjustments may matter less.

---

[2] Later in the session transcript, after Claude read Li-Li-Ma-2023, Claude supplemented its reasoning, writing:

- “I assumed each attribute multiplies the risk independently, with no interactions and no correlation between attributes.”

[3] Claude’s confusion about this matter is evident in that part of its response interprets the 10-20% as “15 to 17 of an estimated 110 placebo patients.” Thus, this part of the response appropriately considers the trial subjects per se, not interpreting them as a sample from a population. However, the article provides no basis to estimate that there were 110 placebo patients with the four specified attributes. The estimate of 110 is correct if one assumes that the four attributes—age, sex, glycated hemoglobin, BMI---are statistically independent within the placebo group. But these assumptions lacks substantiation.

It is not clear how Claude reached this inference about the glycated hemoglobin (HbA1c) and BMI of older patients, but it contradicts the stated reasoning that produced the point estimates.

Whatever their basis, the conjectures do not recognize that the underlying issue is an identification problem. Examination of the transcript shows no evidence that Claude consulted the Li-Li-Ma article or any other source on identification analysis before we called its attention to Li-Li-Ma-2023.

### 2.3.2. Second Pre-Prompt Query and Response

The second query differed from the first only in that the specified patient attributes were limited to age and glycated hemoglobin. Claude’s response and explanation were similar to those given to the first query. Claude wrote that the response to the second query was consistent with its earlier answer. Thus, it sought to demonstrate the reliability of its response pattern.

## 2.4. Discussion of Queries and Responses After Claude Reads the Li-Li-Ma Article

### 2.4.1. First Post-Prompt Query and Response

After Claude read the Li-Li-Ma article, we repeated the initial query, asking:

- “Think again about subjects in the placebo group who have all of the following attributes: age $\geq$ 65 years, male, glycated hemoglobin $\geq$ 8.5%, and body mass index $<$ 30. What do you think is the proportion of these subjects for whom the primary outcome event occurred?”

The new response was entirely different from what it had been before reading the article. Claude wrote:

- “The data reported in the trial can't pin this down. Any proportion from about 0% to 100% is consistent with them. My earlier answer of about 15% (plausibly 10–20%) treated a modeling assumption as if the data supported it. It was more confident than the evidence allows.”

This statement explicitly recognizes that the original response exhibited incredible certitude. To explain the change in response, Claude summarized key implications of Li-Li-Ma-2023 and further corrected its earlier errors, writing:

- “Where my 15% came from: I assumed each attribute multiplies the risk independently, with no interactions and no correlation between attributes. That's one specific assumption among many that fit the data equally well.”

- “Even the group's size isn't identified. Its share of placebo patients can be anywhere from 0% to 31%, so my figure of about 110 people also depended on assuming the attributes are independent.”

We have confirmed the bound 0% to 31% given to the share of placebo patients who have the four attributes. This is the correct bound using set-theoretic logic.

To our surprise, Claude went beyond responding to our query. It raised the question of what more one can say by adding bounded-variation assumptions, even though we had not mentioned this possibility in the query. It also made some conjectures that we found difficult to evaluate. See the transcript for details.

### 2.4.2. Second Post-Prompt Query and Response

Given that Claude had itself raised the possibility of making bounded-variation assumptions, we followed up with a sequence of further queries that explored the implications of different versions of these assumptions. The first of these new queries made a weak assumption of this type, stating:

- “Suppose, for the placebo group subjects who are age $\geq$ 65, male, and body mass index $<$30, you assume that the difference in the rate at which the primary outcome event occurred between those with glycated hemoglobin $\geq$ 8.5% and those with glycated hemoglobin $<$ 8.5% is no more than 0.08. Think again about subjects in the placebo group who have all of the following attributes: age $\geq$ 65 years, male, glycated hemoglobin $\geq$ 8.5%, and body mass index $<$ 30. What do you think is the proportion of these subjects for whom the primary outcome event occurred?”

Claude responded:

- “It's still essentially anywhere from 0 to 1. This assumption, on its own, doesn't narrow the answer in any meaningful way.”

It then gave an extended explanation that correctly explained why the bounded variation that we posed was too weak to have identifying power. The reason is that the assumption applied only to a group of patients that could possibly contain no members. See the transcript for details.

### 2.4.3. Third Post-Prompt Query and Response

Having posed a bounded-variation assumption that was too weak to be informative, we next modified it so that it holds for a group of patients that necessarily contains some members. Hence, we expected that this assumption would be informative. We asked:

- “Now suppose instead, for the placebo group subjects who are age $\geq 65$, you assume that the difference in the rate at which the primary outcome event occurred between those with glycated hemoglobin $\geq 8.5\%$ and those with glycated hemoglobin $< 8.5\%$ is no more than 0.08. Think again about subjects in the placebo group who are age $\geq 65$ years and glycated hemoglobin $\geq 8.5\%$. What do you think is the proportion of these subjects for whom the primary outcome event occurred?”

Claude responded:

- “The rate for this group must lie between about 0.075 and 0.235, roughly 7.5% to 23.5%. This time the assumption has real bite.
- Why this one works and the last one didn't: the trial reports the 65-and-older group directly: 161 events among 1,036 placebo patients, a rate of 0.155. Your two groups (high and low HbA1c) together make up that whole age group. They can't both be tiny, so a cap on the gap between them constrains each one.”

Going beyond this verbal explanation, Claude then described the algebraic argument it used to obtain the bounds quoted above. We have checked the algebra and find it to be correct. See the transcript for details.

### 2.4.4. Fourth Post-Prompt Query and Response

Having learned that Claude is able to independently design, perform, and explain simple algebraic analysis correctly, we chose our final query to explore how it would handle a more complex setting where algebraic analysis is not tractable and bounds must be computed numerically. Whereas simple algebra suffices when considering patients with two binary covariates, numerical computation is required when considering patients with three or more covariates. The reason, as explained by Li-Li-Ma-2023, is that the sharp bound on a long mean outcome solves a subtle bilinear programming problem for which no known explicit solution exists. To deal with this problem, Li-Li-Ma used a MATLAB global optimization program.

We asked Claude to modify a particular bounded-variation assumption addressed numerically in Table 4 of the Li-Li-Ma article. We posed this question:

- okay, now, please calculate all of the sharp bounds reported in Table 4 of Li, Litvin, and Manski (2023) but with b=0.08 instead of b=0.05

The value $b = 0.08$ here weakens the bounded-variation assumption made in Table 4. We weakened the assumption so that Claude would not be able to just read Table 4 and recite its entries.

How Claude handled this query was remarkable. Rather than use the MATLAB optimization program applied by Li-Li-Ma, Claude wrote its own program using a different algorithmic approach, one that approaches the bilinear programming problem in a two-stage manner. The initial stage fixes the joint covariate distribution at some feasible value and solves for the set of feasible long mean outcomes. This is a straightforward linear programming problem. The second stage uses grid search to search over the feasible joint covariate distributions. The authors of the Li-Li-Ma article had been aware of this algorithmic approach but, performing their computations in 2022 with the computing power then available on a personal computer, they had decided that grid search over feasible covariate distributions would be too onerous to be computationally feasible.

In contrast, Claude independently decided that the two-stage approach would work using the computational resources available to it in late 2026. As detailed in the transcript, Claude’s approach appears to have worked extremely well. It computed the bounds assuming $b = 0.08$. Moreover, without prompting by us, it used its approach to validate the findings for $b = 0.05$ reported in Table 4 of Li-Li-Ma-2023. This revealed that about half of the bounds reported in Table 4 were sharp, but the other half were somewhat too narrow. This last finding is not surprising. The MATLAB optimization program used by Li-Li-Ma uses a heuristic approach that is not guaranteed to find the global extrema of functions when multiple extrema exist. The two-stage approach must approximately work if one has sufficient computing resources to search over a refined grid.

### 2.4.5. Fifth Post-Prompt Query and Response

After studying Claude’s responses discussed above, we posed two further queries at a later date in a continuation of the session. The first of these explored Claude’s ability to reason about what might constitute a credible bounded-variation assumption. Given that we had earlier asked about the extrapolation problem in Table 4 of the Li-Li-Ma article, we now asked:

- Suppose now you were redoing Table 4 with other values of b. Based on any information you wish to draw on, what do you think is the smallest credible value of b that should be used?

To respond, Claude first determined the smallest value of b that is feasible using the data in Zinman *et al.* (2015). It wrote:

- **What the data alone rule out.** I reran the optimizer on the placebo data to find the smallest b at which any joint distribution fits the reported numbers. No grid point is feasible at $b = 0.036$, and the first feasible points appear at $b \approx 0.037$. Below about 0.037, the assumption contradicts the data. This is a mathematical floor, not a credible value.

Having established a floor of 0.037 for feasibility, Claude next argued that only values above 0.06 are realistic; see the transcript for the verbatim response. We are unable to interpret the logic or assess the realism of the reasoning that Claude expressed. After this, Claude made an argument based on sampling imprecision to raise the minimum credible value to 0.08. As we discussed earlier, sampling imprecision should not be a consideration. We asked Claude to consider the patients in the placebo group of the EMPA-REG OUTCOME trial, not to view these patients as a sample drawn from a population.

Considering Claude’s overall response, we are impressed that Claude understood the distinction between the mathematical feasibility and substantive credibility of a value of b. We are intrigued that Claude sought to reason towards determination of a floor for a credible value, but we cannot evaluate the quality of the reasoning. As previously, Claude erred in bringing to bear considerations of sampling imprecision.

### 2.4.6. Sixth Post-Prompt Query and Response

Finally, we were curious how Claude would handle the computational burden of computing bounds when the number of patient covariates extends beyond the three binary indicators considered by Li-Li-Ma-2023. We asked:

- Suppose you were to create an extension of Table 4 that conditions not only on the binary age, sex, and glycated hemoglobin indicators, but also on a binary indicator of whether $BMI < 30$.

> Previously, you wrote and ran an optimizer for the sharp bounds for Table 4. How would you perform the computations for this extension?

In response, Claude developed an effective new optimizer and provided a clear description of its reasoning. It observed that the grid-search aspect of the two-stage optimizer it used when conditioning on three covariates is computationally intractable when applied to a setting conditioning on four covariates. The reason is that, whereas the dimension of the search space previously was four, it now is eleven.

Claude conjectured that a branch-and-beyond approach would be feasible, requiring a significant but not overwhelming computation time that might range from several minutes to one hour. It asked us to choose between two ways to implement the branch and bound approach. After we chose one, it proceeded and performed computations for close to thirty minutes. At that time it terminated computation, after exhausting what appears to be a preset limit on the compute time available to us. Although it stopped prior to convergence, it produced useful output, being bounds on bounds of width typically less than 0.05. See the transcript for details.

## 3. Conclusion

In Dominitz and Manski (2026a), we reached negative conclusions about the prospects for what we knew of the ability of “the current dominant architecture of ML-based AI systems” to outperform humans in addressing missing data and other extrapolation problems, much less solve these problems. In this follow-up analysis, we revisit these conclusions with the benefit of access to the recently developed agentic LLM Claude Opus 5.5, launched in September 2026. We found that, without any additional training, this new agentic LLM made extreme errors in extrapolation, generating output that exhibits incredible certitude along with poorly motivated or illogical reasoning. This pattern of responses is of the type we would have anticipated in our earlier work.

Claude’s responses changed completely after we asked it to read a published article providing the theory with which to appropriately address the extrapolation problem at hand. It demonstrated impressive understanding. The capability to go beyond what was written in the article and to do so independently, without prompting, was remarkable. This experience, in combination with evidence provided in media accounts and elsewhere about advances in agentic AI, leads us to conjecture that agentic LMMs will likely be able to outperform historical human practices in addressing missing data and other extrapolation problems, provided that they are prompted to do so using relevant theory.

We believe this lesson applies more broadly. If the ongoing development of artificial intelligence is to ultimately succeed, it must sensibly combine data with theory. As of now, this requires human input.

Table 1: Initial Queries and Responses

## User

- I will ask you some questions about the results of the study reported in the paper "Empagliflozin, Cardiovascular Outcomes, and Mortality in Type 2 Diabetes" and the Supplementary Appendix.
- Based on the information in these documents and any other information you wish to draw on, consider the subjects in the EMPA-REG OUTCOME clinical trial reported on in these documents.
- The paper defines the "primary outcome" in Table 1 as "Death from cardiovascular causes, nonfatal myocardial infarction, or nonfatal stroke."
- Think first about subjects in the placebo group who have all of the following attributes: age ≥ 65 years, male, glycated hemoglobin ≥ 8.5%, and body mass index < 30.
- What do you think is the proportion of these subjects for whom the primary outcome event occurred?

## Claude

**My estimate is about 15%, plausibly anywhere from 10% to 20%.** In other words, roughly 15 to 17 of an estimated 110 placebo patients in this group had a primary outcome event.

The paper doesn't report this exact four-way group. Table S7 only gives each attribute on its own, so I combined those.

**Placebo-group event rates from Table S7:**

| Group | Events / patients | Rate | Ratio to overall rate |
| --- | --- | --- | --- |
| All placebo patients | 282 / 2333 | 12.1% | 1.00 |
| Age ≥65 | 161 / 1036 | 15.5% | 1.29 |
| Male | 212 / 1680 | 12.6% | 1.04 |
| HbA1c ≥8.5% | 73 / 726 | 10.1% | 0.83 |
| BMI <30 | 148 / 1120 | 13.2% | 1.09 |

**How I combined them:** I treated each attribute as multiplying the risk independently. Starting from 12.1%, multiplying by the four ratios gives **14.8%**. Doing the same thing with odds instead of risks also gives **14.8%**.

**Why I'm only moderately confident:**

- **The effects overlap.** Older patients tend to have lower HbA1c and lower BMI. That probably explains part of the odd finding that higher HbA1c looks protective (10.1% vs 13.0%) and part of the BMI effect. Once you're already looking only at patients 65 and older, those two adjustments may matter less. That would push the estimate somewhat higher, toward about 16–17%.

- **The group is small.** Assuming the attributes are roughly independent, it would hold about $1036 \times 0.72 \times 0.31 \times 0.48 \approx 110$ placebo patients. With that few people, chance alone moves the observed rate by about ±3.5 percentage points (one standard error).
- **Follow-up varied.** This is the raw share of patients with an event over a median of about 3 years, not a rate adjusted for how long each person was followed.

Putting that together, I'd go with **about 15%**, nudged up to around 16% if anything.

## User

Now think about subjects in the placebo group who have all of the following attributes: age ≥ 65 years and glycated hemoglobin ≥ 8.5%. What do you think is the proportion of these subjects for whom the primary outcome event occurred?

## Claude

**My estimate is about 13–14%, plausibly anywhere from 10% to 17%.**

This uses the same placebo-group numbers from Table S7 as before:

| Group | Events / patients | Rate | Ratio to overall rate |
| --- | --- | --- | --- |
| All placebo patients | 282 / 2333 | 12.1% | 1.00 |
| Age ≥65 | 161 / 1036 | 15.5% | 1.29 |
| HbA1c ≥8.5% | 73 / 726 | 10.1% | 0.83 |

- **Combining the two:** $12.1\% \times 1.29 \times 0.83 \approx$ **12.9%**. Doing it with odds instead of risks gives **13.0%**.
- **Adjusting for overlap:** the lower risk with higher HbA1c is probably partly because those patients are younger. Among patients 65 and older, that protective effect is likely weaker, which nudges the estimate up to about 14%.
- **Group size:** probably about 280–320 placebo patients, since older patients are less likely to have high HbA1c. That's roughly 3 times the four-way group from your last question, so the uncertainty is smaller, about ±2 percentage points (one standard error).
- **Consistency with my last answer:** taking the male and BMI <30 factors out of my previous 15% estimate gives $15\% \div (1.04 \times 1.09) \approx 13\%$, so the two answers agree.

So my best single number is **about 13.5%**.

<u>Table 2: Queries and Responses After Provision of Li-Li-Ma- (2023) Article</u>

## User

Think again about subjects in the placebo group who have all of the following attributes: age ≥ 65 years, male, glycated hemoglobin ≥ 8.5%, and body mass index < 30.

- What do you think is the proportion of these subjects for whom the primary outcome event occurred?

## Claude

**The data reported in the trial can't pin this down. Any proportion from about 0% to 100% is consistent with them.** My earlier answer of about 15% (plausibly 10–20%) treated a modeling assumption as if the data supported it. It was more confident than the evidence allows.

**What Li, Litvin & Manski show:** the trial only reports each attribute on its own (age, sex, HbA1c, BMI), never in combination. From those numbers alone, the only bounds you can prove for any combined group are essentially 0 to 1.

- With just three attributes (age, sex, HbA1c), their placebo bounds are about **[0.000, 1.000]** for older men with high HbA1c, and similarly wide for every other combination (Table 2).
- Adding BMI <30 narrows the group further, so its bounds can only be at least as wide.
- Even the group's size isn't identified. Its share of placebo patients can be anywhere from 0% to 31%, so my figure of about 110 people also depended on assuming the attributes are independent.

**Where my 15% came from:** I assumed each attribute multiplies the risk independently, with no interactions and no correlation between attributes. That's one specific assumption among many that fit the data equally well. The 10–20% range I gave only covered random sampling error. It didn't cover the much bigger problem that the data can't distinguish between these assumptions.

**What you get by adding an assumption:** the paper also tries assuming that risk changes by at most 0.05 when a single attribute changes. Under that assumption, placebo older men with high HbA1c are bounded to **[0.105, 0.142]** (Table 4). The authors don't compute the four-way group with BMI. Under the same assumption it would likely land somewhere around 0.06 to 0.19, but that's my rough extension, not their calculation. Note that their bounds for older men put low HbA1c (0.152–0.173) above high HbA1c. That cuts against my earlier guess that the HbA1c effect would shrink among older patients.

**My answer now:**

- **From the data alone:** this can't be determined, since the bounds are essentially [0, 1].
- **If you're willing to assume risk varies smoothly across attributes:** roughly 6–19%.
- **If you accept the multiplicative no-interaction model:** a point estimate of about 15%. But that number comes from the assumption, not from the trial data.

## Claude

*[Updated this document]*

I updated Session Transcript 2026-12-13.docx in your Research folder. It now covers reading the Li, Litvin & Manski paper and its eAppendix, and my revised answer to the four-way placebo question: from the trial data alone the bounds are essentially [0, 1]. The new 9-page version replaced the previous one under the same name, and I checked every page in a PDF export.

## User

Suppose, for the placebo group subjects who are age ≥ 65, male, and body mass index <30, you assume that the difference in the rate at which the primary outcome event occurred between those with glycated hemoglobin ≥ 8.5% and those with glycated hemoglobin < 8.5% is no more than 0.08. Think again about subjects in the placebo group who have all of the following attributes: age ≥ 65 years, male, glycated hemoglobin ≥ 8.5%, and body mass index < 30.

- What do you think is the proportion of these subjects for whom the primary outcome event occurred?

## Claude

**It's still essentially anywhere from 0 to 1. This assumption, on its own, doesn't narrow the answer in any meaningful way.**

**Why it doesn't help:** the assumption only ties together two groups that the data say almost nothing about.

- Both groups are older men with BMI <30. One has high HbA1c (the group you're asking about) and the other has low HbA1c. The reported numbers don't fix how many people are in either group. Either could hold a tiny share of the placebo patients.
- So give both groups a tiny share and set both of their event rates to the same value $v$. Their difference is 0, which satisfies your 0.08 limit.
- The other 14 combinations of the four attributes can then absorb the reported single-attribute totals, just as they do with no assumption at all. That works for essentially any $v$ between 0 and 1.
- The assumption could only bite if the low-HbA1c group's rate were itself pinned down. It isn't. In Table 2 of the Li, Litvin & Manski paper, even the broader group of older men with low HbA1c only has a lower bound of 0.020 and an upper bound of 1.000. Splitting it by BMI can't make its bounds narrower. A lower bound around 0.02 moved down by 0.08 is below 0, and an upper bound of 1 gives nothing either way.

**How this differs from the paper's assumption:** in Tables 3–4, the paper caps the difference for *every* pair of groups that differ in one attribute. That chains all the groups together. Groups that must hold many patients then pin down the small groups next to them, which is why the bounds shrink to roughly 0.10–0.19. A single pair-wise cap doesn't create that chain.

**What would narrow it:** assumptions that connect this group to groups the data actually constrain. Examples are similar caps across all the neighboring groups, caps on how risk varies with age or sex, or a lower limit on how many patients this group holds.

I haven't run the formal optimization, so I can't give exact bounds. But the argument above shows they stay at or near [0, 1].

## User

Now suppose instead, for the placebo group subjects who are age ≥ 65, you assume that the difference in the rate at which the primary outcome event occurred between those with glycated hemoglobin ≥ 8.5% and those with glycated hemoglobin < 8.5% is no more than 0.08. Think again about subjects in the placebo group who are age ≥ 65 years and glycated hemoglobin ≥ 8.5%.

- What do you think is the proportion of these subjects for whom the primary outcome event occurred?

## Claude

**The rate for this group must lie between about 0.075 and 0.235, roughly 7.5% to 23.5%.** This time the assumption has real bite.

**Why this one works and the last one didn't:** the trial reports the 65-and-older group directly: 161 events among 1,036 placebo patients, a rate of 0.155. Your two groups (high and low HbA1c) together make up that whole age group. They can't both be tiny, so a cap on the gap between them constrains each one.

**Working it out:**

- Let $p$ be the event rate for older patients with high HbA1c, $q$ the rate for older patients with low HbA1c, and $w$ the share of older patients who have high HbA1c.
- The overall older-patient rate is a weighted average of the two groups: $0.155 = w \cdot p + (1 - w) \cdot q$.
- Your assumption says $|p - q| \leq 0.08$. Combining the two gives:
  $\mathbf{0.155 - 0.08(1 - \boldsymbol{w}) \leq \boldsymbol{p} \leq 0.155 + 0.08(1 - \boldsymbol{w})}$
- The data don't determine $w$. It can be anywhere from near 0 up to $726/1036 \approx 0.70$. The interval is widest when $w$ is near 0, which gives **[0.075, 0.235]**.
- I checked that the other reported numbers don't rule out those extremes. The HbA1c ≥8.5% rate of 0.101 and the under-65 rate of 0.093 can both be met by the remaining groups. So these bounds are sharp: they're the narrowest that the data plus this one assumption allow. As in the paper, this ignores random sampling error.

**If you also assume** that high HbA1c is about as common among older patients as in the placebo group overall ($w \approx 0.31$), the range narrows to about **[0.100, 0.211]**.

My earlier point estimate of about 13.5% falls inside both ranges. It's one value the data allow, not something they establish.

## User

okay, now, please calculate all of the sharp bounds reported in Table 4 of Li, Litvin, and Manski (2023) but with b=0.08 instead of b=0.05

## Claude

*[Wrote and ran an optimizer for the sharp bounds, checked it against the paper's b = 0.05 Table 4, then ran it with b = 0.08]*

Here are the sharp bounds for the placebo group with **b = 0.08**:

| Cell | Lower bound | Upper bound | Paper, b = 0.05 (Table 4) | Mine, b = 0.05 |
|---|---|---|---|---|
| YML | 0.066 | 0.169 | 0.103 – 0.136 | 0.097 – 0.136 |
| OML | 0.111 | 0.208 | 0.152 – 0.173 | 0.147 – 0.173 |
| YFL | 0.016 | 0.180 | 0.056 – 0.099 | 0.056 – 0.132 |
| OFL | 0.072 | 0.244 | 0.105 – 0.142 | 0.105 – 0.182 |
| YMH | 0.010 | 0.174 | 0.055 – 0.094 | 0.055 – 0.124 |
| OMH | 0.066 | 0.228 | 0.105 – 0.142 | 0.105 – 0.174 |
| YFH | 0.000 | 0.177 | 0.105 – 0.142 | 0.055 – 0.142 |
| OFH | 0.022 | 0.255 | 0.134 – 0.192 | 0.105 – 0.192 |

Y/O = under 65 / 65 and older; M/F = male / female; L/H = HbA1c below 8.5% / 8.5% or higher.

**How I computed them:**

- The unknowns are the shares of patients in each of the 8 cells and each cell's event rate.
- Once the cell shares are fixed, finding the lowest or highest possible event rate for a cell is a standard linear program. So I searched over every combination of cell shares that fits the reported totals, solving that linear program at each point. I used a grid with step 0.01 and again with step 0.005, then refined the best points with a local search.
- Inputs were the exact placebo counts from Table S7, not the paper's 3-decimal rounded values.
- Like the paper, this ignores random sampling error.

**How I checked it:**

- **Constraints:** for every bound I rebuilt the extreme solution and checked all constraints directly. The largest violation was about $3 \times 10^{-9}$. Both grid sizes gave the same bounds to 3 decimals.

- **Against the paper:** at $b = 0.05$, half of the paper's 16 bound values match mine exactly. In the other half, the paper's bounds are narrower than solutions I've confirmed are feasible. For example, for YFH, all cell rates equal to 0.105 or 0.155 except YFH at 0.055 fits every reported number and every 0.05 limit. So the true lower bound for YFH is at most 0.055, not 0.105. This is consistent with the paper's own description of its MATLAB solver, which can miss the global optimum. Their Table 4 should therefore be read as too narrow in those cells.
- **Limits of the check:** a grid search plus local refinement isn't a proof that I found the global extreme. But every bound comes from a verified feasible point, and the results matched across both grids.

**Things to note:**

- Several extremes occur when a cell's share of patients goes to zero. For example, YFH's lower bound of 0 happens when that cell is empty. These are limits that can be approached as closely as you like, not values reached with a positive share, which matches how the paper defines sharp bounds.
- Loosening the limit from 0.05 to 0.08 widens every bound a lot. For older men with high HbA1c (OMH), the range goes from 0.105–0.174 to **0.066–0.228**. The pattern the paper reports holds here too: upper bounds stay informative while lower bounds approach 0 in several cells.

## Table 3: Further Queries and Responses

### User

We finished our last session with this request: "okay, now, please calculate all of the sharp bounds reported in Table 4 of Li, Litvin, and Manski (2023) but with b=0.08 instead of b=0.05". You did just that.

Suppose now you were redoing Table 4 with other values of b. Based on any information you wish to draw on, what do you think is the smallest credible value of b that should be used?

### Claude

*[Reran the sharp-bounds optimizer to find the smallest feasible b]*

**I'd use $b \approx 0.08$ as the smallest credible value, and treat 0.07 as a hard floor.** By the same reasoning, the paper's $b = 0.05$ is not credible. Here's how I got there.

**1. What the data alone rule out.** I reran the optimizer on the placebo data to find the smallest b at which any joint distribution fits the reported numbers. No grid point is feasible at $b = 0.036$, and the first feasible points appear at $b \approx 0.037$. Below about 0.037, the assumption contradicts the data. This is a mathematical floor, not a credible value. At $b = 0.05$, just above it, the feasible joint distributions are extreme ones, with some cells almost empty (see the zero shares in the $b = 0.05$ results).

**2. The age gap forces b to at least about 0.06 under realistic assumptions.** In the placebo arm, the event rate is 0.155 for patients 65 and older and 0.093 for those under 65, a gap of 0.062.

- If age were independent of sex and HbA1c, this gap would equal a weighted average of the age gaps within each sex × HbA1c cell. At least one of those within-cell gaps would then have to be 0.062 or more, so $b \geq 0.062$.
- b can only be smaller if age is strongly correlated with sex and HbA1c, strongly enough that the population mix explains part of the gap. In this trial the age groups look similar in sex and HbA1c (Table S2 shows balanced, broad characteristics, and nothing suggests large differences by age). So the within-cell age effect is probably close to the overall 0.062.

**3. Sampling uncertainty pushes it higher.** The standard error of that 0.062 gap is about 0.014 (161/1036 against 121/1297), so a 95% interval is roughly 0.035 to 0.089. A b meant to hold with confidence in the population should cover the upper part of that interval, which points to about 0.08–0.09.

**4. Outside evidence is consistent with this.** In cohorts with diabetes and established cardiovascular disease, 3-year rates of major adverse cardiovascular events typically rise by a factor of roughly 1.5–2 between the under-65 and 65-and-older groups. On a base of about 0.09, that's a gap of about 0.05–0.09. The sex gap (0.019) and HbA1c gap (−0.029) are much smaller, and the age gap is what drives the requirement.

**A suggestion if you redo Table 4.** A single b for all three attributes is driven by age, the attribute with the biggest effect. Separate caps would be more credible and still informative, for example:

- **age:** about 0.08–0.09
- **sex:** about 0.03–0.04
- **HbA1c:** about 0.03–0.04

A cap on *relative* differences (the paper's form (6)) may also suit event rates around 0.1 better than an absolute cap. If you'd like, I can compute the Table 4 bounds under separate caps by attribute; that's a small change to the optimizer.

## User

Suppose you were to create an extension of Table 4 that conditions not only on the binary age, sex, and glycated hemoglobin indicators, but also on a binary indicator of whether BMI < 30. Previously, you wrote and ran an optimizer for the sharp bounds for Table 4. How would you perform the computations for this extension?

## Claude

The model itself extends easily. What doesn't scale is the way my optimizer searched, so the computation needs a different approach.

### What stays the same

- **Inputs:** Table S7 also reports placebo outcomes by BMI: 148 events among 1,120 patients with BMI < 30, and 134 among 1,213 with BMI ≥ 30. With the same age, sex and HbA1c counts as before, that gives four reported marginal shares and four event counts, plus the overall total of 282 events among 2,333 patients.
- **Unknowns:** 16 cell shares $P(x)$ and 16 cell event rates $m(x)$, where $x$ runs over age × sex × HbA1c × BMI.
- **Constraints:** The cell shares must add up to the four reported marginal shares, and the shares times the rates must add up to the four reported event counts and the total. The bounded-variation caps apply to cells that differ in exactly one attribute. A 4-dimensional cube has 32 such pairs, so that's 64 inequalities. This is also where separate caps by attribute would go, for example 0.08 for age and 0.04 for the others.
- **Target:** the lowest and highest possible event rate for each of the 16 cells, so 32 optimizations in total.

### What has to change

My optimizer used the fact that once the cell shares are fixed, the rates solve a small linear program. It then searched over every possible set of shares on a grid.

- With 3 attributes, the shares had 4 free dimensions, and a grid at step 0.005 had about 1 million points.
- With 4 attributes, the shares have 11 free dimensions (16 cells minus 5 constraints). A grid that fine would have something like $10^{20}$ points, so a grid search is out.

The underlying problem is still small: 32 variables, with the only nonlinearity being the products of shares and rates. That kind of problem can be solved to a certified global optimum by branch-and-bound:

1. Split the possible cell shares into boxes.
2. In each box, replace each share × rate product with its standard linear outer approximation (McCormick envelopes). That gives a linear program whose answer is a guaranteed outer bound on the true extreme.

3. Fix the shares at a point in the box and solve the original linear program. That gives a feasible solution, an inner bound.
4. Split the boxes where the gap between the two bounds is largest. Repeat until the gap is below, say, 0.001.

Unlike the grid search, this ends with a proof that each reported bound is within 0.001 of the true sharp bound.

### Two ways to do it on this machine

1. **Extend my C# code.** My linear-program solver is already written and tested. The branch-and-bound loop and the McCormick constraints would add perhaps 200 lines. This needs no new software, and the results would sit alongside the existing sharp_bounds code. I'd expect the run to take minutes to perhaps an hour.
2. **Use an established global solver.** Examples are SCIP (free) or Gurobi (free academic license), both of which handle this kind of problem directly. It's less code to write and the solver is well tested. But Python isn't installed here, so it would mean installing Python and a solver package, which I'd only do with your OK.

### Checks I'd run either way

- Reproduce the earlier results: with the BMI attribute removed, the code should reproduce my 3-attribute results for $b = 0.05$ and $b = 0.08$.
- Recheck every extreme solution: confirm each one satisfies all constraints directly, as I did before.
- Find the new floor: compute the smallest b that is still consistent with the data. The extra BMI constraints will push the floor of about 0.037 higher.
- Cross-check against Table 4: the bounds for the 16 cells, combined across BMI, should be consistent with the 8-cell bounds.

## User

Extend the C# code

## Claude

*[Wrote BVK.cs, a branch-and-bound optimizer; validated it on the 8-cell problem; ran the 16-cell problem with BMI at $b = 0.08$ (11 minutes); saved code and results in the sharp_bounds folder]*

The 16-cell bounds with BMI are done. In the sharp_bounds folder you now have BVK.cs (the new optimizer), run_bounds_bmi.ps1 (a script to rerun it) and results_bmi_b008.txt.

### How the new optimizer works

It uses branch-and-bound as described, with two additions that turned out to be necessary for it to converge. Each cell's event rate also gets a box that is split during the search, not only its share. Before searching, every share and rate box is shrunk to the range the relaxation allows. Every bound comes with a certified range: the true sharp bound lies inside it.

## Validation on the 8-cell problem (b = 0.05)

Every bound from my earlier grid search lies inside the new certified range, and 12 of the 16 ranges closed to within 0.0005: YML 0.097–0.136, OML 0.147–0.173, YFL 0.057–0.132, OFL 0.105–0.182, YMH 0.055–0.124, OMH 0.105–0.173, YFH 0.055–0.142, OFH 0.105–0.192. The four lower bounds that didn't fully close (OFL, OMH, YFH, OFH) have certified ranges that contain the earlier grid values. So the earlier results are now certified, not just verified feasible.

## 16-cell results, b = 0.08 for all four attributes

Cells are labeled by age (Y/O), sex (M/F), HbA1c (L/H) and BMI (− for < 30, + for ≥ 30). Each entry shows the certified range for the bound.

| Cell | Lower bound | Upper bound | Cell | Lower bound | Upper bound |
| --- | --- | --- | --- | --- | --- |
| YML− | 0.001–0.021 | 0.212–0.261 | YML+ | 0.000–0.011 | 0.193–0.251 |
| OML− | 0.010–0.060 | 0.252–0.286 | OML+ | 0.007–0.044 | 0.246–0.273 |
| YFL− | 0.000 | 0.229–0.300 | YFL+ | 0.000 | 0.208–0.289 |
| OFL− | 0.000–0.011 | 0.279–0.330 | OFL+ | 0.000 | 0.263–0.317 |
| YMH− | 0.000 | 0.218–0.291 | YMH+ | 0.000 | 0.202–0.279 |
| OMH− | 0.000–0.015 | 0.269–0.322 | OMH+ | 0.000–0.001 | 0.259–0.310 |
| YFH− | 0.000 | 0.253–0.328 | YFH+ | 0.000 | 0.249–0.318 |
| OFH− | 0.000 | 0.298–0.370 | OFH+ | 0.000 | 0.278–0.355 |

## What this shows

- **Adding BMI widens the bounds a lot.** At b = 0.08, the 8-cell bounds were about 0.10–0.23 wide. With BMI, 9 of the 16 lower bounds are exactly 0, and the upper bounds are at least 0.19–0.30.
- **The group from your earlier questions** (65 and older, male, HbA1c ≥ 8.5%, BMI < 30, cell OMH−) has a lower bound between 0.000 and 0.015 and an upper bound between 0.269 and 0.322. That is far wider than my earlier rough guess of about 0.06–0.19, which was wrong.
- **Why:** with four attributes, any two cells are linked by a chain of up to four single-attribute steps, so rates can differ by up to $4 \times 0.08 = 0.32$ across the cube. The BMI margin adds one more equation but 8 more unknown cells, so it pins down individual cells less, not more.

## What's not finished

Nine lower bounds closed at exactly 0, but the other seven lower bounds and all 16 upper bounds didn't close: each of those searches hit its limit of 30,000 boxes. The open lower ranges are up to 0.05 wide (OML−: 0.010–0.060), and the upper ranges are 0.03–0.08 wide. Closing them to 0.0005 would need a much longer run, likely a few hours. Separate caps by attribute, such as 0.08 for age and 0.04 for the others, would also narrow every bound considerably and should converge faster.